\pdfoutput=1
\documentclass[11pt]{article}
\usepackage{uoi-preprint}

\usepackage{graphicx}
\usepackage{booktabs}
\usepackage{array}
\usepackage{tabularx}
\usepackage{siunitx}
\usepackage{float}
\usepackage[section]{placeins}
\usepackage{pgfplots}
\pgfplotsset{compat=1.18}
\usepackage[round]{natbib}

\usepackage{hyperref}
\hypersetup{
  colorlinks=true, linkcolor=preprintlink, citecolor=preprintlink, urlcolor=preprintlink,
  pdftitle={Young Workers and Generative-AI-Exposed Occupations: Evidence from the Current Population Survey, 2015-2026},
  pdfauthor={Manu Bhardwaj},
  pdfkeywords={generative AI, young workers, entry-level employment, occupational exposure, Current Population Survey},
}

\newcolumntype{L}[1]{>{\raggedright\arraybackslash}p{#1}}
\newcolumntype{Y}{>{\raggedright\arraybackslash}X}
\pgfplotsset{
  paper/.style={
    axis lines=left, axis line style={-, black!70}, tick style={black!60},
    label style={font=\small}, tick label style={font=\footnotesize},
    every axis plot/.append style={line width=0.9pt},
  },
}

\title{Young Workers and Generative-AI-Exposed Occupations: Evidence from the Current Population Survey, 2015--2026}
\author{Manu Bhardwaj}
\affiliation{Unified Open Intelligence}
\email{manu@uoi.ai}
\date{November 2026}

\begin{document}
\urlstyle{same}
\maketitle

\begin{abstract}
Payroll records show that employment of U.S. workers aged 22 to 25 fell behind in the occupations most exposed to generative artificial intelligence after late 2022. I test whether public survey data show the same shift. Using 141 monthly files of the Current Population Survey (January 2015 to October 2026) and exposure quintiles frozen on employment in a base year (December 2021 to November 2022), I estimate a pre-specified triple difference: the change in the ratio of employment in the two most exposed quintiles to the three least exposed at ages 22--25, relative to the same ratio at ages 35--49. This ratio of ratios fell 9.0\% between the base year and December 2024 to October 2026 (95\% confidence interval 3.2\% to 14.4\%, household-clustered bootstrap, used for every interval below). Four qualifiers matter. About 38\% of the estimate (13\% to 92\%) comes from a rise in the older group's ratio, and against ages 50--64 the interval includes zero. The shift is concentrated in December 2025 to October 2026, which differs from the three earlier annual pools (not pre-specified). The base-year ratio was already below most of 2015--2019. At a window matched to the payroll study, the within-age ratio at ages 22--25 fell 9.2\% (1.4\% to 16.9\%), below the 19\% payroll gap. Four alternative exposure measures give negative estimates; a 2015--2019 placebo is near zero. The survey measures where people work, not hiring, and the design does not identify the effect of generative AI.
\end{abstract}

\section{Introduction}
\label{sec:introduction}

Is generative artificial intelligence (AI) closing the entry door to professional work? Recent payroll evidence suggests it may be. In anonymized payroll records from ADP, employment of workers aged 22 to 25 in the occupations most exposed to large language models fell about 11\% between late 2022 and June 2026, while employment of the same age group in the least exposed occupations grew about 10\%, a relative gap of 19\% \citep[p.~3]{brynjolfsson2026}. Public industry statistics point the same way in computer systems design and management consulting \citep{wu2026}. Over the same years the unemployment rate of recent college graduates rose further above the rate for all workers \citep{nyfed2026}, software job postings fell faster than postings overall \citep{indeed2026postings}, and executives made public statements about AI and junior hiring that point both ways (Appendix~\ref{app:statements}).

The payroll evidence has two limits. It comes from the client firms of one payroll provider, which over-represent exposed occupations \citep[p.~6]{brynjolfsson2026}, and its authors find a much smaller gap in the American Community Survey through 2024 \citep[pp.~28--29]{brynjolfsson2026}. They also plot their own monthly CPS series by age and exposure through June 2026, describe it as too noisy in fine age-occupation cells to assess with confidence, and draw no inference from it \citep[pp.~28, 122--126]{brynjolfsson2026}. This paper asks whether public national survey data, through October 2026, show young workers shifting away from exposed occupations relative to older workers when those cells are pooled and the test is fixed in advance, and whether the shift is as large as the payroll figure.

I use the Current Population Survey (CPS) basic monthly files from January 2015 to October 2026. I assign each occupation the GPT-4-based exposure rating of \citet{eloundou2024}, the measure behind the payroll study's headline figures, and freeze exposure quintiles on employment in the year before ChatGPT's release. The main estimate is a triple difference (DDD): the change in the log ratio of employment in the two most exposed quintiles to employment in the three least exposed at ages 22--25, minus the same change at ages 35--49. It is a ratio of ratios, not a change in the level of young workers' employment. The design, the periods and the inference were fixed in a written analysis plan before any estimate was computed. Every departure from it is labeled.

The answer is yes, with qualifiers. Between December 2021--November 2022 and December 2024--October 2026, the exposed-to-less-exposed employment ratio at ages 22--25 fell 9.0\% relative to the same ratio at ages 35--49, a ratio of ratios (95\% CI 3.2\% to 14.4\%). Four alternative exposure measures agree in sign, and a 2015--2019 placebo finds no comparable shift. But about 38\% of the estimate (95\% CI 13\% to 92\%) comes from the older group's ratio rising, the household-clustered interval includes zero against ages 50--64, most of the shift appears in December 2025 to October 2026, which differs from the earlier three (not pre-specified), and the base year already sat below most of 2015--2019. At a window matched to the payroll study, the within-age ratio for 22- to 25-year-olds fell 9.2\% (95\% CI 1.4\% to 16.9\%; the occupation-jackknife interval just includes zero), about half the payroll figure.

The paper makes three contributions.
\begin{itemize}\itemsep0pt
  \item A pre-specified test of the payroll finding in public national survey data that pools the fine cells the payroll study found too noisy, with frozen exposure quintiles, inference that respects the CPS rotation, and a second implementation of the main estimate, independent except for the occupation-mapping rules.
  \item A decomposition and timing analysis that show how much of the headline depends on the comparison group, on the level of the base year and on 2026, and a like-for-like comparison with the payroll estimate.
  \item A comparison of the survey estimate with the published payroll, industry and platform evidence (Table~\ref{tab:studies}).
\end{itemize}

\section{Related Work}
\label{sec:related}

The literature on generative AI and early-career work asks three questions: which jobs are exposed, whether employment in exposed jobs has changed, and whether AI helps novices produce more. Table~\ref{tab:studies} summarizes the seven studies closest to the question of this paper. They come from a logged search of three databases on 15 November 2026; Appendix~\ref{app:search} gives the protocol.

\begin{table}[t]
\centering
\caption{Reviewed Studies of Exposure, Employment and Productivity}
\label{tab:studies}
\footnotesize
\setlength{\tabcolsep}{4pt}
\begin{tabularx}{\linewidth}{@{}L{2.3cm} L{2.75cm} L{2.55cm} L{2.35cm} Y@{}}
\toprule
Study & Data and period & Design & Sample & Main finding (as reported) \\
\midrule
\citet{eloundou2024} & Task ratings (data years and country not in the published text) & Human and model exposure ratings & Occupations & 1.8\% of jobs have over half of tasks affected; just over 46\% with complementary software \\ \addlinespace
\citet{brynjolfsson2026} & ADP payroll, Jan 2021--Jun 2026 (Jan 2018 panel for regressions) & Exposure quintiles; occupation regressions & 3.5--5 million workers a month & Ages 22--25: top two quintiles $-11\%$, bottom three $+10\%$, a 19\% relative gap (21 points); via hiring \\ \addlinespace
\citet{wu2026} & Quarterly Workforce Indicators, 2006--2025 & Young-to-older ratios vs.\ 2007--2019 drift & 5 industries, 47 states and DC & Ages 22--24 departures $-20.6\%$ (computer services), $-18.4\%$ (consulting), unadjusted $p = .030$, $.033$; 3 others not clear \\ \addlinespace
\citet{liu2026} & Freelance platform, Sep 2021--Aug 2023 & Difference in differences & 1.6 million jobs, 1,082 submarkets & Exposed submarkets: postings $-0.221$, transaction value $-0.315$ (log); bids per job $+0.138$ \\ \addlinespace
\citet{brynjolfsson2025} & Support chats, Sep 2019--Jun 2021 & Staggered rollout; event study & 5,172 agents & Resolutions per hour $+15.2\%$; $+36\%$ in lowest skill quintile; no significant gain at top \\ \addlinespace
\citet{noy2023} & Online experiment, Jan--Feb 2023 & Preregistered randomized trial & 453 professionals & Time $-40\%$, quality $+18\%$; inequality between workers fell \\ \addlinespace
\citet{dellacqua2026} & Consulting firm, 2023 & Preregistered field experiment & 758 consultants & Inside frontier: quality $+29.9$ to $+33.9\%$, 22.5\% to 27.6\% faster; outside: correct answers $-19$ points \\
\bottomrule
\end{tabularx}
\floatnote{Numbers are as reported by each study's authors, not reproduced; page and section locators are in the text. \citet{liu2026}: statistics from the authors' manuscript \citep{liu2026preprint}. \citet{noy2023}: dates and setting from the authors' post-review manuscript \citep[pp.~3, 6]{noy2023manuscript}. \citet{eloundou2024}: summarized from the published abstract; the ratings used in this paper come from the authors' public data file \citep{openai2024gpts}.}
\end{table}

\paragraph{Exposure measures}
\citet{eloundou2024} propose a framework that rates how relevant large language models are to the tasks workers perform, applied by human raters and by a language model; roughly 1.8\% of jobs could have over half their tasks affected, rising to just over 46\% once complementary software is counted. Later measures score occupations by observed use of AI assistants \citep{tomlinson2026,massenkoff2026} or adapt an ability-based exposure index to language models \citep{felten2023}. All describe potential or use, not employment outcomes. I use the alternatives as robustness checks (Section~\ref{sec:robust}).

\paragraph{Employment and hiring}
Three studies measure outcomes. \citet{brynjolfsson2026} follow employment by age and exposure quintile in ADP payroll records through June 2026. They find the young-worker gap described in the introduction, no significant gap for older age groups, and a divergence that came through lower hiring rather than more separations \citep[p.~16]{brynjolfsson2026}. The gap shrinks when occupations' college share is controlled, and declines are concentrated where AI use substitutes for human tasks rather than complements them \citep[pp.~1, 13]{brynjolfsson2026}. \citet{wu2026} use the public Quarterly Workforce Indicators for five professional-service industries in 47 states and the District of Columbia. Against each industry's 2007--2019 drift, the ratio of jobs held at ages 22--24 to jobs held at ages 25--54 departed from trend in computer systems design and management consulting (unadjusted $p = .030$ and $.033$), but not in accounting, law offices or engineering \citep[pp.~8--10]{wu2026}. On an online freelance platform, \citet{liu2026} find that postings and transaction value fell in exposed submarkets after ChatGPT's release while bids per job rose \citep[pp.~20--28]{liu2026preprint}. Only the payroll study's appendix looks at the CPS by age and exposure through 2026, descriptively and without inference, and it lists four earlier CPS analyses of entry-level work \citep[pp.~122--126]{brynjolfsson2026}. None pre-specifies an estimate in public national data that pools the age-occupation cells, which is the gap this paper fills.

\paragraph{Productivity and novice workers}
The experimental and firm evidence agrees that generative AI narrows performance gaps. In a software firm's customer support, an AI assistant raised productivity most for the least skilled and newest agents \citep[pp.~911, 916]{brynjolfsson2025}. In an online experiment, ChatGPT made professionals' writing faster and better and reduced inequality between workers \citep{noy2023}. Among consultants, AI raised quality and speed on tasks inside the frontier of model capability, more for the weaker half, but lowered accuracy on a task outside it \citep[Sections~4.1--4.2]{dellacqua2026}. These results suggest two opposite effects on demand for novices: firms may hire more of them because AI makes them productive sooner, or fewer because AI does what they used to do. None of the three studies measures hiring. Two surveys outside the United States, of employees in mainland China \citep{liu2025} and of undergraduates at one Hong Kong university \citep{li2025}, relate generative-AI literacy and attitudes to self-rated job performance and job expectations; both are cross-sectional and self-reported, and neither measures employment.

\section{Data}
\label{sec:data}

\paragraph{Sample}
The data are the CPS basic monthly public-use files from January 2015 to October 2026 \citep{census2026cps}: 141 files, because no October 2025 file was released. The sample is employed adult civilians aged 22 to 64 (at work, or with a job but absent), weighted by the composited final weight that the Bureau of Labor Statistics uses for labor-force estimates. The files hold 6,366,368 such person-month records from 830,551 households. The primary estimate uses 605,192 of them: ages 22--25 and 35--49 in the base year and the main post period. The sample includes part-time workers and students who work.

\paragraph{Occupations}
Occupations are Census 2018 codes from January 2020. Earlier months carry 2010 codes, which I map to 2018 codes with the Census crosswalk \citep{census2018crosswalk}. Where a 2010 code splits into several 2018 codes (53 codes), each person is allocated across the destinations in proportion to their 2020--2021 employment. Split codes hold 20.1\% of weighted employment in 2015--2019, but only 3.6\% is held by people whose destinations fall on both sides of the exposure contrast. Appendix~\ref{app:crosswalk} gives the coding rules.

\paragraph{Exposure}
The main measure is the GPT-4-based $\beta$ rating of \citet{eloundou2024}, taken from the authors' public occupation-level file \citep{openai2024gpts}: tasks rated exposed to a language model alone count in full and tasks exposed only with complementary software count at half weight. I average ratings from O*NET-SOC occupations to six-digit SOC codes \citep{onet2019crosswalk} and assign each SOC code to the CPS occupation code that matches it most specifically. Every employed person in the sample receives a score.

\paragraph{Frozen quintiles}
I rank occupations into employment-weighted quintiles using employed workers aged 22 to 64 in December 2021 to November 2022, the year before ChatGPT's release. The cut-offs are 0.140, 0.327, 0.445 and 0.531. Realized quintile shares range from 18.4\% to 22.0\% of base-year employment because occupations cannot be split. The cut-offs are never recomputed. The exposed side is the top two quintiles (Q4--Q5) and the less exposed side the bottom three (Q1--Q3), as in the payroll study. Four alternative measures serve as robustness checks: the human-rated version of the same measure \citep{eloundou2024}, AI applicability scores \citep{tomlinson2026}, the language-modeling AI occupational exposure index \citep{felten2023} and an observed-usage measure \citep{massenkoff2026}.

\section{Empirical Strategy}
\label{sec:method}

\paragraph{Estimand}
Let $E^{g}_{a,p}$ be weighted employment of age group $a$ in exposure group $g \in \{H, L\}$ (Q4--Q5 and Q1--Q3), summed over the months of period $p$, and
\begin{equation}
  \mathrm{LR}_{a,p} = \ln\!\left( E^{H}_{a,p} / E^{L}_{a,p} \right).
  \label{eq:lr}
\end{equation}
The within-age difference in differences is $\mathrm{DD}_a = \mathrm{LR}_{a,\mathrm{post}} - \mathrm{LR}_{a,\mathrm{pre}}$, and the main estimate is
\begin{equation}
  \mathrm{DDD} = \mathrm{DD}_{22\text{--}25} - \mathrm{DD}_{35\text{--}49}
  = \ln\!\left[ \frac{E^{H}_{y,\mathrm{post}} / E^{L}_{y,\mathrm{post}}}{E^{H}_{y,\mathrm{pre}} / E^{L}_{y,\mathrm{pre}}} \right]
  - \ln\!\left[ \frac{E^{H}_{o,\mathrm{post}} / E^{L}_{o,\mathrm{post}}}{E^{H}_{o,\mathrm{pre}} / E^{L}_{o,\mathrm{pre}}} \right],
  \label{eq:ddd}
\end{equation}
with $y$ = ages 22--25 and $o$ = ages 35--49. The DDD is a ratio of ratios. A value of $-0.095$ means that the exposed-to-less-exposed employment ratio of 22- to 25-year-olds fell 9.0\% relative to the same ratio of 35- to 49-year-olds; it does not mean that young workers' exposed employment fell 9.0\%. Percentages are $100(e^{x} - 1)$ for a log-point estimate $x$. $\mathrm{DD}_{22\text{--}25}$ alone is closest in construction to the payroll figure, which compares exposure groups within ages 22--25 with no older group.

\paragraph{Identifying assumption}
The older group absorbs forces that move all workers between exposed and less exposed occupations, such as sector cycles. The DDD is zero if, absent other forces, the young group's log ratio would have moved like the older group's. That assumption is a threat in two ways: forces other than generative AI may have hit young workers in exposed occupations after 2022, and the older group's own ratio may move for reasons of its own. I therefore report the share of the DDD that comes from the comparison group, $-\mathrm{DD}_{35\text{--}49}/\mathrm{DDD}$, called the control-group share, and the estimate against other comparison groups.

\paragraph{Periods and comparisons}
The base year (pre period) is December 2021 to November 2022. The main post period is December 2024 to October 2026 (22 files). Four annual pools, each December to November and the last ending in October 2026, show timing. A quarterly event study measures each quarter against the reference quarter September to November 2022. A placebo repeats the design within 2015--2019, comparing 2018--2019 with 2015. Secondary estimates use ages 50--64 as the comparison, ages 26--30 and 31--34 as treated groups, and workers with a bachelor's degree or higher (CPS education codes 43 to 46).

\paragraph{Inference}
A CPS household is interviewed in up to eight months. The plan's bootstrap resamples households with replacement within each month (the within-month bootstrap), 999 times with a fixed seed (20261115), and takes the 2.5th and 97.5th percentiles. Because it treats a household's months as independent, I added before estimation a household-clustered bootstrap that resamples each household once across all its months. Its standard error for the primary estimate (0.031) is 1.76 times the within-month one. Unless stated otherwise, ``95\% CI'' in the text means the household-clustered interval; the tables report both. The minimum detectable effect (MDE) at 80\% power and a two-sided 5\% test is 2.8 times the household-clustered standard error, treating that standard error as known.

\paragraph{Pre-specification and departures}
The analysis plan was written on 15 November 2026 and frozen before the first estimate was computed. It fixed the sample, the exposure measure, the quintile rule, the periods, the DDD and the reading rule: a negative interval that excludes zero would be reported as a shift away from exposed occupations, compared in size, not in kind, with the payroll figure, and never as an effect caused by AI. Three departures were recorded before estimation: a substitute SOC link for the language-modeling index, a third fallback tier for residual occupation codes, and the household-clustered bootstrap. The occupation mapping rule, recorded before estimation as an implementation detail, departs from the plan's wording; its literal reading is reported. After seeing preliminary results, I added seven analyses that were not pre-specified: a bootstrap over 51 state units, which covers repeated interviews and geographic correlation; a jackknife that drops one of 525 occupation codes at a time; the matched-window comparison; the event study against the whole base year; the control-group share; the literal reading of the plan's occupation mapping; and the rule that an interval is described as excluding zero only if both the within-month and household-clustered intervals exclude it. After the results were known, I added an eighth at a reviewer's request: a test of whether the last annual pool differs from the earlier three, with the same two bootstraps. The text and tables label each of them.

\paragraph{Replication}
A second implementation, written from the raw files without reading the first one's code, reproduced the primary DDD exactly (difference below $10^{-15}$ log points; tolerance 0.005). Parsing, the sample, weights, periods, quintile arithmetic and the formula were independent. The occupation mapping and fallback rules were not, because the second implementation read the written decision record.

\section{Results}
\label{sec:results}

\subsection{Primary Estimate}

Table~\ref{tab:estimates} reports the estimates. Employment of 22- to 25-year-olds shifted away from the occupations most exposed to generative AI relative to 35- to 49-year-olds. The exposed-to-less-exposed ratio at ages 22--25 fell 9.0\% relative to the same ratio at ages 35--49 (DDD $-0.095$, a ratio of ratios; 95\% CI $-0.155$ to $-0.032$). The within-month interval ($-0.129$ to $-0.060$), the state bootstrap ($-0.153$ to $-0.043$) and the occupation jackknife ($-0.166$ to $-0.023$) also exclude zero, and dropping any single occupation leaves the estimate between $-0.105$ and $-0.086$. The MDE is 0.088, well below the 0.211 log points that correspond to the 19\% payroll gap, so these data could detect a shift of that size. The result is consistent with a relative shift of young workers away from exposed occupations; it does not show that AI caused the shift.

\begin{table}[t]
\centering
\caption{Employment Shift Away From Exposed Occupations: Main Estimates}
\label{tab:estimates}
\small
\setlength{\tabcolsep}{4.5pt}
\begin{tabular}{@{}l S[table-format=-1.3] S[table-format=-2.1] l l S[table-format=1.3]@{}}
\toprule
& & & \multicolumn{2}{c}{95\% CI} & \\
\cmidrule(lr){4-5}
Estimate & {Log points} & {Percent} & {Household-clustered} & {Within-month} & {MDE} \\
\midrule
\multicolumn{6}{@{}l}{\emph{Main post period, Dec 2024--Oct 2026}} \\
DDD, 22--25 vs.\ 35--49 (primary) & -0.095 & -9.0 & $-0.155$ to $-0.032$ & $-0.129$ to $-0.060$ & 0.088 \\
DD within 22--25 & -0.059 & -5.7 & $-0.114$ to $-0.002$ & $-0.090$ to $-0.025$ & 0.081 \\
DD within 35--49 & 0.036 & 3.6 & $0.010$ to $0.062$ & $0.022$ to $0.049$ & 0.036 \\
DDD, 22--25 vs.\ 50--64 & -0.051 & -5.0 & $-0.111$ to $0.011$ & $-0.087$ to $-0.016$ & 0.088 \\
DDD, 26--30 vs.\ 35--49 & -0.055 & -5.4 & $-0.107$ to $-0.004$ & $-0.083$ to $-0.029$ & 0.075 \\
DDD, 31--34 vs.\ 35--49 & -0.044 & -4.3 & $-0.096$ to $0.009$ & $-0.069$ to $-0.017$ & 0.074 \\
DDD, bachelor's degree or higher & -0.085 & -8.1 & $-0.179$ to $0.010$ & $-0.141$ to $-0.028$ & 0.138 \\
\addlinespace
\multicolumn{6}{@{}l}{\emph{Annual pools, DDD 22--25 vs.\ 35--49}} \\
Dec 2022--Nov 2023 & -0.040 & -3.9 & $-0.099$ to $0.017$ & $-0.076$ to $-0.0002$ & 0.085 \\
Dec 2023--Nov 2024 & -0.032 & -3.1 & $-0.098$ to $0.032$ & $-0.067$ to $0.004$ & 0.095 \\
Dec 2024--Nov 2025 & -0.060 & -5.9 & $-0.127$ to $0.010$ & $-0.100$ to $-0.022$ & 0.096 \\
Dec 2025--Oct 2026 & -0.129 & -12.1 & $-0.201$ to $-0.058$ & $-0.172$ to $-0.088$ & 0.103 \\
Last pool minus mean of earlier three\textsuperscript{a} & -0.085 & -8.1 & $-0.147$ to $-0.025$ & $-0.120$ to $-0.050$ & 0.087 \\
\addlinespace
\multicolumn{6}{@{}l}{\emph{Placebo and matched window}} \\
Placebo DDD, 2018--2019 vs.\ 2015 & 0.016 & 1.6 & $-0.036$ to $0.069$ & $-0.014$ to $0.046$ & 0.073 \\
DD within 22--25, Apr--Jun 2026\textsuperscript{a} & -0.097 & -9.2 & $-0.185$ to $-0.014$ & $-0.156$ to $-0.033$ & 0.129 \\
DDD, Apr--Jun 2026\textsuperscript{a} & -0.155 & -14.3 & $-0.254$ to $-0.059$ & $-0.218$ to $-0.085$ & 0.140 \\
\bottomrule
\end{tabular}
\floatnote{Author's calculations from the CPS basic monthly public-use files, January 2015 to October 2026 \citep{census2026cps}. Each row is the change in $\ln(E^{H}/E^{L})$, employment in exposure quintiles Q4--Q5 over Q1--Q3 (GPT-4-based rating of \citet{eloundou2024}, quintiles frozen on the base year), from the base year December 2021--November 2022 to the period named; the placebo compares 2018--2019 with 2015. DDD rows subtract the same change for the comparison age group (a ratio of ratios). Intervals are percentiles of 999 bootstrap replications: household-clustered resamples each household once across its months; within-month resamples households within each month (pre-specified). MDE: 2.8 times the household-clustered standard error, in log points. Log points to three decimals; interval ends that would round to zero are shown to four. \textsuperscript{a}Not pre-specified.}
\end{table}

\subsection{Decomposition and Comparison Groups}

Part of the DDD comes from the comparison group. Within ages 22--25 alone, the exposed-to-less-exposed ratio fell 5.7\% (DD $-0.059$; 95\% CI $-0.114$ to $-0.002$; the occupation-jackknife interval, $-0.125$ to 0.008, includes zero). Within ages 35--49 the ratio rose (DD 0.036; 0.010 to 0.062). The control-group share is therefore 38\% (95\% CI 13\% to 92\%). In employment shares, the exposed quintiles held 31.4\% of employment at ages 22--25 in the base year and 30.1\% in the post period; at ages 35--49 they held 40.3\% and 41.2\%.

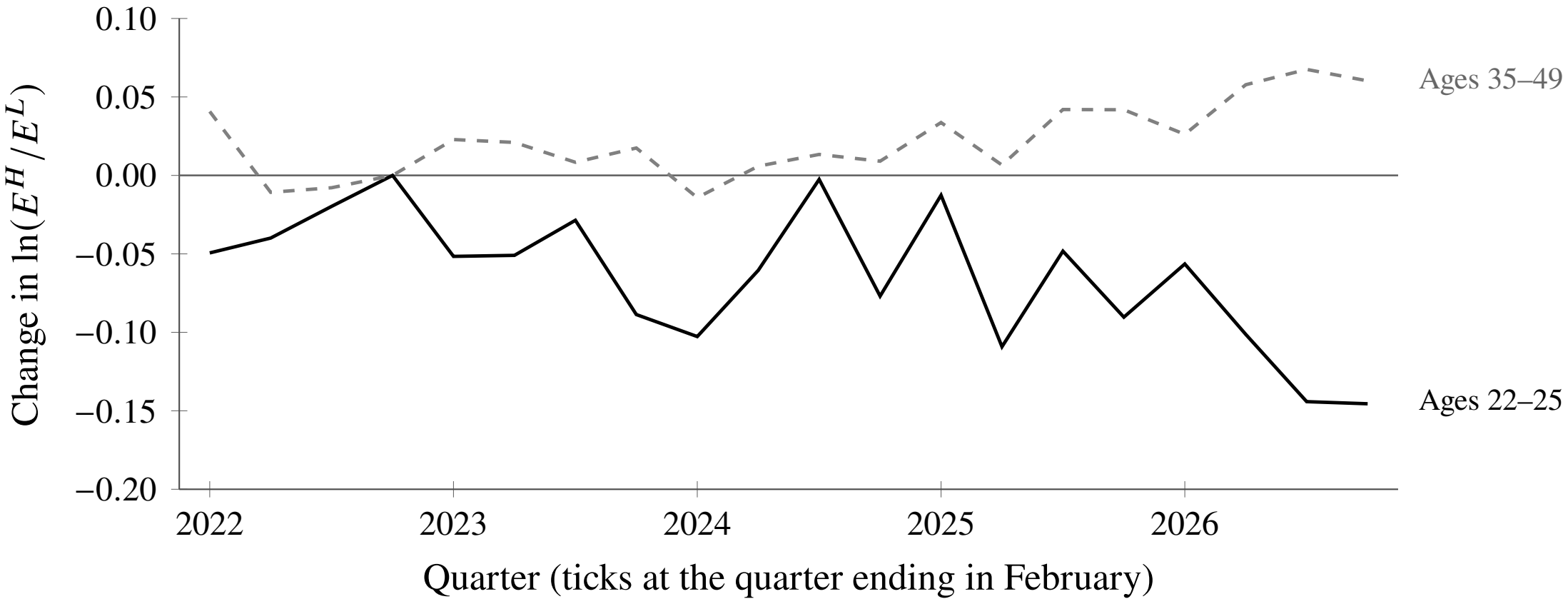
\begin{figure}[t]
\centering
\begin{tikzpicture}
\begin{axis}[paper, width=0.78\linewidth, height=0.36\linewidth,
  xmin=-3.5, xmax=16.5, ymin=-0.20, ymax=0.10, clip=false,
  xtick={-3,1,5,9,13}, xticklabels={2022,2023,2024,2025,2026},
  xlabel={Quarter (ticks at the quarter ending in February)},
  ylabel={Change in $\ln(E^{H}/E^{L})$},
  ytick={-0.20,-0.15,-0.10,-0.05,0,0.05,0.10},
  yticklabel style={/pgf/number format/fixed, /pgf/number format/fixed zerofill, /pgf/number format/precision=2}]
\draw[black!60, line width=0.5pt] (axis cs:-3.5,0) -- (axis cs:16.5,0);
\addplot[black, solid] table[x=t, col sep=comma, restrict x to domain=-3:16,
  y expr={ln(\thisrow{idx_22_25_q45}/\thisrow{idx_22_25_q123})}] {data/employment_index_main.csv};
\addplot[black!50, dashed] table[x=t, col sep=comma, restrict x to domain=-3:16,
  y expr={ln(\thisrow{idx_35_49_q45}/\thisrow{idx_35_49_q123})}] {data/employment_index_main.csv};
\node[anchor=west, font=\scriptsize] at (axis cs:16.6,-0.145) {Ages 22--25};
\node[anchor=west, font=\scriptsize, text=black!60] at (axis cs:16.6,0.060) {Ages 35--49};
\end{axis}
\end{tikzpicture}
\caption{Exposed-to-Less-Exposed Employment Ratio by Age Group: Falling at Ages 22--25, Rising at Ages 35--49}
\label{fig:index}
\floatnote{Author's calculations from the CPS basic monthly public-use files \citep{census2026cps}. Each line is $\ln(I^{H}/I^{L})$ for one age group, where $I^{g}$ is the quarterly mean of monthly weighted employment in exposure group $g$ (Q4--Q5 or Q1--Q3) divided by its mean in the quarter ending November 2022; zero is that quarter's ratio. Quarters end February 2022 to November 2026; the quarters ending November 2025 and November 2026 hold two months each. Point estimates only; the DDD in Table~\ref{tab:estimates} pools whole periods instead of single quarters. Ratios within an age group are less affected than levels by the January population-control revisions.}
\end{figure}

Figure~\ref{fig:index} shows the two within-age log ratios quarter by quarter: the young group's falls below its late-2022 level and the older group's rises above it. In levels, by the quarter ending August 2026 employment of 22- to 25-year-olds in Q4--Q5 stood at 95.8 against a base of 100 in the quarter ending November 2022 (95\% CI 87.2 to 105.0), while their employment in Q1--Q3 stood at 110.6 (103.6 to 117.8). At ages 35--49 the order is reversed: 109.6 in Q4--Q5 (95\% CI 105.6 to 113.8) and 102.4 in Q1--Q3 (99.0 to 105.5).

The size of the DDD (a ratio of ratios) depends on the comparison group, because ages 35--49 are the only older group whose exposed-to-less-exposed ratio rose. The within-age DDs are $-0.019$ at ages 26--30 (95\% CI $-0.066$ to 0.027), $-0.008$ at ages 31--34 ($-0.054$ to 0.039) and $-0.008$ at ages 50--64 ($-0.036$ to 0.019), against 0.036 at ages 35--49 (0.010 to 0.062). Against ages 50--64 the young group's ratio-of-ratios shift is 5.0\% (DDD $-0.051$), and its household-clustered interval ($-0.111$ to 0.011) includes zero, although the within-month ($-0.087$ to $-0.016$) and state-bootstrap ($-0.106$ to $-0.004$) intervals do not. Treating older bands as the treated group gives DDDs (ratios of ratios) of $-0.055$ for ages 26--30 (95\% CI $-0.107$ to $-0.004$) and $-0.044$ for ages 31--34, whose household-clustered interval includes zero; because the within-age changes of those bands are small, these mostly repeat the rise at ages 35--49.

\subsection{Timing}
\label{sec:timing}

The shift is concentrated in 2026, not spread evenly since November 2022. Against the same base year, the annual DDDs (ratios of ratios) are $-0.040$, $-0.032$ and $-0.060$ for the three years to November 2025, each with a household-clustered interval that includes zero, and $-0.129$ for December 2025 to October 2026 (95\% CI $-0.201$ to $-0.058$). A test that was not pre-specified, added after these estimates were known, finds that the last pool differs from the earlier ones: its DDD minus the mean of the three earlier annual DDDs is $-0.085$ log points (95\% CI $-0.147$ to $-0.025$; within-month $-0.120$ to $-0.050$). Against each earlier pool in turn the difference is $-0.089$ ($-0.159$ to $-0.018$), $-0.097$ ($-0.169$ to $-0.025$) and $-0.068$ ($-0.134$ to $-0.003$); the within-month intervals also exclude zero, and against December 2024 to November 2025 the household-clustered interval only just does. The test compares pools of the same series with the same bootstrap draws, so it allows for sampling error, not for later revisions. The 2026 months are also the least sampled: the files hold 41,268 employed records a month on average in the base year and 36,604 in the last pool, so later files or revisions could change the picture.

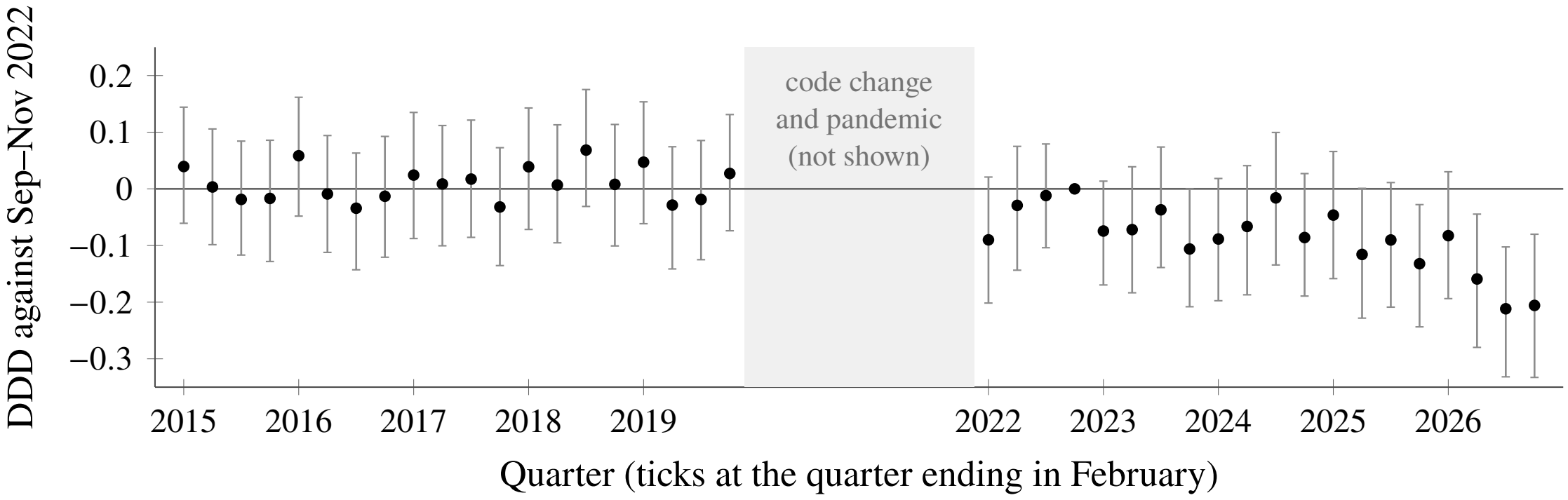
\begin{figure}[t]
\centering
\begin{tikzpicture}
\begin{axis}[paper, width=0.9\linewidth, height=0.29\linewidth,
  ymin=-0.35, ymax=0.25, xmin=-32, xmax=17,
  xlabel={Quarter (ticks at the quarter ending in February)},
  ylabel={DDD against Sep--Nov 2022},
  xtick={-31,-27,-23,-19,-15,-3,1,5,9,13},
  xticklabels={2015,2016,2017,2018,2019,2022,2023,2024,2025,2026},
  ytick={-0.3,-0.2,-0.1,0,0.1,0.2},
  yticklabel style={/pgf/number format/fixed, /pgf/number format/precision=1}]
\fill[black!6] (axis cs:-11.5,-0.35) rectangle (axis cs:-3.5,0.25);
\node[font=\scriptsize, text=black!55, align=center] at (axis cs:-7.5,0.12) {code change\\and pandemic\\(not shown)};
\draw[black!60, line width=0.5pt] (axis cs:-32,0) -- (axis cs:17,0);
\addplot[black, only marks, mark=*, mark size=1.1pt,
  error bars/.cd, y dir=both, y explicit, error bar style={black!45, line width=0.5pt}]
  table[x=t, y=coef, col sep=comma, restrict x to domain=-31:-12,
    y error plus expr=\thisrow{ci_high_xmonth}-\thisrow{coef},
    y error minus expr=\thisrow{coef}-\thisrow{ci_low_xmonth}] {data/event_study_main.csv};
\addplot[black, only marks, mark=*, mark size=1.1pt,
  error bars/.cd, y dir=both, y explicit, error bar style={black!45, line width=0.5pt}]
  table[x=t, y=coef, col sep=comma, restrict x to domain=-3:16,
    y error plus expr=\thisrow{ci_high_xmonth}-\thisrow{coef},
    y error minus expr=\thisrow{coef}-\thisrow{ci_low_xmonth}] {data/event_study_main.csv};
\end{axis}
\end{tikzpicture}
\caption{Quarterly Estimates: The Shift Appears Mostly From Late 2025}
\label{fig:event}
\floatnote{Author's calculations from the CPS basic monthly public-use files \citep{census2026cps}. Each point is a quarter's DDD in log points (ages 22--25 vs.\ 35--49, Q4--Q5 vs.\ Q1--Q3, a ratio of ratios) against the reference quarter September--November 2022, as the plan specified; the reference quarter is zero by construction. Bars are household-clustered bootstrap 95\% intervals; Table~\ref{tab:event} flags the quarters where the within-month interval also excludes zero. Quarters ending February 2020 to November 2021 are omitted: the first mixes two occupation codings and the rest span the pandemic. Quarters before 2020 use 2010 codes mapped to 2018 codes. Against the whole base year every point would be 0.032 higher.}
\end{figure}

The event study of quarterly DDDs (ratios of ratios) against September to November 2022 shows the same timing (Figure~\ref{fig:event}; Table~\ref{tab:event}). Of 31 quarters before the reference quarter (23 shown in Figure~\ref{fig:event}), none has a coefficient whose within-month and household-clustered intervals both exclude zero. Of 16 quarters after it, five do, and four of those five end in November 2025 or later; the fifth, the quarter ending November 2023, only marginally (household-clustered upper bound $-0.0003$).

The base year was itself low. The reference quarter sits 0.032 log points above the base-year average, so against the whole base year (not pre-specified) every coefficient is 0.032 higher. On that basis the quarter ending August 2026 stands at $-0.179$ (95\% CI $-0.278$ to $-0.083$), but most 2015--2019 quarters lie above zero, two with both intervals excluding zero (February 2016, 0.091; August 2018, 0.101). The young group's relative exposed share, measured by this ratio of ratios, was therefore already lower in the base year than in most of 2015--2019. Part of the relative decline may have happened between 2019 and 2022, across the occupation-code change and the pandemic, which this design cannot examine. This is the largest threat to reading the post-2022 estimates as a post-ChatGPT change.

\subsection{Robustness Across Exposure Measures}
\label{sec:robust}

All four alternative measures give a negative DDD (a ratio of ratios) whose within-month and household-clustered intervals both exclude zero (Figure~\ref{fig:measures}; Table~\ref{tab:robust} in the appendix), although the occupation-jackknife interval includes zero for three of the four. The estimates range from $-0.065$ to $-0.074$, all smaller than the main estimate. The language-modeling index is not a clean check: its own 2015--2019 placebo is 0.059 (95\% CI 0.009 to 0.111), a pre-existing trend in the opposite direction. Reading the plan's occupation mapping literally, so that each CPS code averages every SOC code it matches, changes the score of 58 codes and gives a larger estimate, $-0.117$ (95\% CI $-0.176$ to $-0.056$; not pre-specified). The rule used in this paper gives the smaller estimate.

\begin{figure}[t]
\centering
\begin{tikzpicture}
\begin{axis}[paper, width=0.5\linewidth, height=0.32\linewidth,
  xmin=-0.18, xmax=0.01, ymin=0.5, ymax=5.5,
  xlabel={DDD, Dec 2024--Oct 2026 vs.\ base year (log points)},
  ytick={1,2,3,4,5},
  yticklabels={Observed usage, Language-modeling index, AI applicability, Human-rated $\beta$, GPT-4 $\beta$ (main)},
  xtick={-0.15,-0.10,-0.05,0},
  xticklabel style={/pgf/number format/fixed, /pgf/number format/fixed zerofill, /pgf/number format/precision=2},
  xmajorgrids, grid style={black!12}]
\draw[black!60, line width=0.5pt] (axis cs:0,0.5) -- (axis cs:0,5.5);
\addplot[black, only marks, mark=*, mark size=1.5pt,
  error bars/.cd, x dir=both, x explicit, error bar style={black!45, line width=0.6pt}]
  table[x=value, y=y, col sep=comma,
    x error plus expr=\thisrow{ci_high_xmonth}-\thisrow{value},
    x error minus expr=\thisrow{value}-\thisrow{ci_low_xmonth}] {data/ddd_forest_measures.csv};
\end{axis}
\end{tikzpicture}
\caption{The Primary Estimate Under Five Exposure Measures}
\label{fig:measures}
\floatnote{Author's calculations from the CPS basic monthly public-use files \citep{census2026cps}. Primary DDD (ages 22--25 vs.\ 35--49, a ratio of ratios) under each measure; bars are household-clustered bootstrap 95\% intervals. Measures: \citet{eloundou2024}, GPT-4-based and human ratings; \citet{tomlinson2026}; \citet{felten2023}; \citet{massenkoff2026}, where the exposed side is the top two quartiles of positive scores.}
\end{figure}
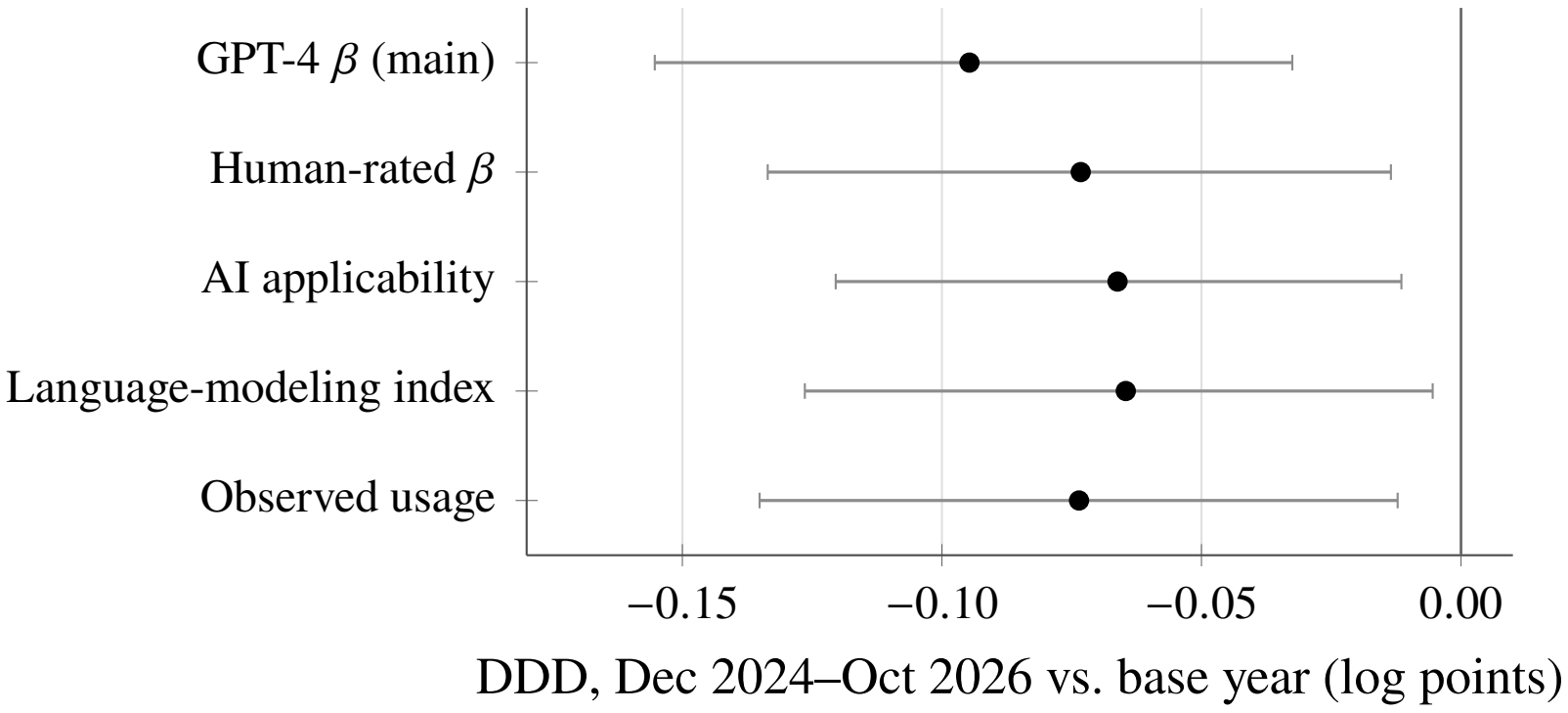

\subsection{Placebo and College Graduates}

Within 2015--2019 the design finds no comparable shift. The placebo DDD (a ratio of ratios) for 2018--2019 against 2015 is 0.016 (95\% CI $-0.036$ to 0.069), and none of the four single-year placebos has an interval that excludes zero under both bootstraps. Within ages 22--25 alone, the placebo DD is 0.031; its within-month interval (0.004 to 0.058) excludes zero, its household-clustered interval ($-0.018$ to 0.080) does not. The placebo compares years within 2015--2019; it does not test the level of the base year against them, which the event study shows to be lower. Among workers with a bachelor's degree or higher, the DDD (a ratio of ratios) is $-0.085$, close to the primary estimate, but its household-clustered interval ($-0.179$ to 0.010) includes zero because the subgroup is smaller.

\subsection{Matched-Window Comparison With the Payroll Estimate}

The payroll figure is a within-age gap at June 2026 against a late-2022 base, so the closest CPS quantity is the within-age DD for a window ending in June 2026, not the pooled DDD (this comparison was not pre-specified). For April to June 2026 against the base year, the exposed-to-less-exposed ratio at ages 22--25 fell 9.2\% (DD $-0.097$; 95\% CI $-0.185$ to $-0.014$). The payroll figure, $-0.211$ in log points, lies below that interval: at a matched date, the change in public survey data is smaller. The comparison is fragile at the low end. The occupation-jackknife interval of the same DD just includes zero ($-0.196$ to 0.002), and the longer March--June window gives $-0.079$ with a household-clustered interval that includes zero ($-0.164$ to 0.002). As DDDs (ratios of ratios) against ages 35--49, the same windows are closer to the payroll figure: $-0.155$ for April--June and $-0.133$ for March--June (95\% CI $-0.231$ to $-0.045$).

\section{Discussion}
\label{sec:discussion}

\subsection{What the Estimates Show}

The CPS shows a change in composition, not in hiring. Relative to older workers, young workers are less often found in exposed occupations than in 2022. Without an employer identifier or hires by occupation, the CPS cannot say whether firms hired fewer young workers, young workers chose other occupations, or older workers' exposed share grew for other reasons; the decomposition shows the last channel is sizable. The pattern is consistent with exposure to generative AI changing demand for young workers in exposed occupations, but it is not proof, because the same years brought high interest rates, the unwinding of the 2021 technology hiring boom and a slowing labor market. The payroll study reports that controlling for occupations' interest-rate exposure leaves its estimate almost unchanged \citep[pp.~1, 23]{brynjolfsson2026}; the CPS design here has no such control.

The timing is hard to read. The last annual pool differs from the earlier three, in a test that was not pre-specified (Section~\ref{sec:timing}). If the release of ChatGPT in November 2022 were the trigger, a steadier decline from 2023 might be expected. A late shift could reflect later, more capable tools, slower adoption by firms, or forces specific to 2025--2026; these data cannot tell them apart, and the least sampled months are the most likely to move with new files.

\subsection{Payroll, Survey and Productivity Evidence}

The CPS agrees with the payroll evidence in direction and disagrees in size. At a matched window, the survey's within-age change is about half the payroll figure. This is in line with the payroll study's own comparison with the American Community Survey (ACS), where the 2022--2024 gap between the most and least exposed quintiles (Q5 vs.\ Q1) for ages 22--25 was $-0.022$ (interval $-0.055$ to 0.011) against $-0.132$ in ADP, which led its authors to conclude that ``the magnitude of the divergence appears specific to the ADP sample, but its direction is consistent'' \citep[pp.~28--29]{brynjolfsson2026}. Their own tests narrow the candidate explanations. Restricting the ACS to full-time wage and salary workers barely changes its gap ($-0.019$), so ``differences in worker coverage account for little of the discrepancy''; the two sources agree within professional, information and financial services, and the discrepancy is concentrated in education, health and public administration, where the authors also flag ACS weighting changes \citep[pp.~28--29]{brynjolfsson2026}. Their results are also similar without a balanced panel of firms \citep[p.~24]{brynjolfsson2026}. Two candidates remain for the CPS gap: ADP over-represents exposed occupations \citep[p.~6]{brynjolfsson2026}, and new, smaller businesses are not well represented in it \citep[pp.~24--25]{brynjolfsson2026}. ADP also counts only full-time workers \citep[p.~6]{brynjolfsson2026}, while the CPS sample here includes part-time workers; I have not estimated a full-time restriction. The CPS DDD (a ratio of ratios) against ages 35--49 is closer in size to the payroll figure, but it answers a different question.

The shift is consistent with the lower-demand reading of the productivity studies (Section~\ref{sec:related}), but neither the CPS nor the payroll data can separate it from cyclical forces. The industry evidence of \citet{wu2026} suggests that the shift is uneven: young employment departed from trend in computer services and consulting but not in accounting, law offices or engineering.

\subsection{Labor-Market Signals, 2025--2026}

Other series point the same way, but none separates AI from the cycle or from graduate supply. The unemployment rate of recent college graduates aged 22 to 27 rose from 4.0\% in November 2022 to 5.2\% in September 2026, while the rate for all workers went from 3.4\% to 4.0\%; their underemployment rose from 39.0\% to 42.5\%, close to its November 2019 level of 42.6\% (seasonally adjusted three-month averages, as reported by \citealp{nyfed2026}). Among all workers aged 20 to 24, unemployment rose from 6.8\% in November 2022 to 7.5\% in October 2026 \citep{bls2026}.

Postings show the same tilt. Indeed's index of software development postings fell from 142.5 on 30 November 2022 to 81.4 on 6 November 2026, while the index for all postings fell from 146.7 to 104.6 \citep{indeed2026postings}; by my calculation these are 57\% and 71\% of their November 2022 levels. Entry-level postings on Indeed fell 7.5\% in the year to May 2026 while senior postings rose 14.7\% \citep{aidala2026}. In Revelio Labs' data, active postings in computer and mathematical occupations in October 2026 were 68\% of their November 2022 level, against 73\% for all occupations (my calculation), and Revelio's seasonally adjusted hiring rate in those occupations, a rate as published by the source, fell from 0.368 in November 2022 to 0.270 in October 2026 \citep{revelio2026}. Postings are not hires, and only the Indeed seniority series has a seniority level. Executive statements, listed with their exact words in Table~\ref{tab:statements}, point both ways: some describe hiring freezes or smaller teams, others defend or expand entry-level hiring. Practitioner reports of large output gains, such as one engineer's self-reported 3,000 pull requests in a month (Appendix~\ref{app:statements}), measure volume, not headcount, code quality or junior hiring.

\subsection{Implications}

If entry-level places in exposed occupations are shrinking, the loss is not only current jobs but the experience through which new workers become productive. Because the payroll shortfall came through hiring rather than separations \citep[p.~16]{brynjolfsson2026}, policies that add paid entry-level places, rather than relabel existing ones, are the ones to evaluate \citep{wu2026}; staggered roll-out across firms would give them a counterfactual. These are implications to test, not findings of this paper.

\section{Limitations}
\label{sec:limitations}

\paragraph{Identification} The design does not establish that generative AI caused the shift. It compares how employment is spread across occupations by age and cannot separate AI from interest rates, the technology hiring cycle, graduate supply or the 2024--2026 slowdown. It measures composition, not hiring, among employed civilians aged 22--64; it says nothing directly about hires, about entrants who are not yet employed, or about workers outside that population.

\paragraph{Fragility} The size of the estimate depends on the comparison group, since ages 35--49 are the only older group whose exposed share rose, and it rests mostly on the most recent, least sampled months: a test that was not pre-specified finds the last annual pool's DDD below those of the earlier three, so later files or revisions to those months would move the estimate most. The young group's relative exposed share was already lower in the base year than in most of 2015--2019, and the design cannot tell whether part of the relative decline happened between 2019 and 2022, across the occupation-code change and the pandemic, rather than after 2022.

\paragraph{Measurement and inference} Each exposure measure is mapped from SOC or O*NET codes to coarser Census codes by a rule that changes the estimate, and the replication was not independent on that rule. Occupation codes break in January 2020 and weights include January population-control revisions. The sample includes part-time workers and students who work, unlike the payroll data. The household-clustered and state bootstraps address the CPS rotation but still ignore the survey's strata and replicate weights. Analyses that were not pre-specified (Section~\ref{sec:method}) are not confirmatory tests, and the many estimates reported carry no adjustment for multiple testing. The analysis plan and its departure log have not been deposited in a public registry. The quintile edges differ from the payroll study's, so the comparison is one of size, not kind.

\paragraph{Review} The review covers nine studies from three databases searched on one day; Semantic Scholar rate-limited three of the eight queries. The payroll study is a working paper on proprietary data. Three summaries rest on less than the published full text: \citet{liu2026} (authors' manuscript), \citet{eloundou2024} (published abstract; its public ratings were used directly) and \citet{noy2023} (setting from the authors' manuscript). One relevant published study could not be reviewed. \citet{baird2026} report, in the publisher's abstract, that firms' adoption of an AI coding assistant was associated with a 3\% to 5\% higher monthly probability of hiring software engineers, driven by entry-level hires. That result runs against the pattern described here, but the published text could not be read and the only open full text, an earlier working paper, reports different estimates, so it was left out of the review. The market signals and statements are descriptive, self-reported or unaudited.

\section{Conclusion}
\label{sec:conclusion}

Public survey data are consistent with the direction of the payroll evidence: since 2022, employment of 22- to 25-year-olds has shifted away from the occupations most exposed to generative AI compared with workers aged 35 to 49. Within ages 22--25 the shift is about half the payroll figure at a matched date; about two-fifths of the triple difference comes from a rise in older workers' exposed share; and most of it falls in 2026, from a base year that was already low. Whether it reflects AI or the cycle is the next question, and it needs data the CPS lacks: hires by firm, age and occupation, and firms' adoption of AI.

\section*{Data and Code Availability}
All inputs are public: the CPS basic monthly files, the Census and O*NET crosswalks, and the published exposure measures. The code, the analysis plan, the record of departures, the results ledger with every estimate cited here, and a data manifest with file hashes are available from the author on request until a public repository exists.

\section*{Use of Generative AI}
Generative-AI assistants were used extensively in this work: to draft and edit the text, to write and run the analysis code, and to check numbers and citations against the results ledger and the cited sources. The author directed the work, reviewed the results and takes full responsibility for the content.

\bibliographystyle{plainnat}
\bibliography{references}

\begin{thebibliography}{32}
\providecommand{\natexlab}[1]{#1}
\providecommand{\url}[1]{\texttt{#1}}
\expandafter\ifx\csname urlstyle\endcsname\relax
  \providecommand{\doi}[1]{doi: #1}\else
  \providecommand{\doi}{doi: \begingroup \urlstyle{rm}\Url}\fi

\bibitem[Aidala and Puri(2026)]{aidala2026}
Felix Aidala and Sneha Puri.
\newblock The labor market is tilting toward seniority.
\newblock Indeed Hiring Lab, July 2026.
\newblock URL
  \url{https://hiringlab.indeed.com/2026/07/23/the-labor-market-is-tilting-toward-seniority/}.

\bibitem[Amodei(2026)]{amodei2026}
Dario Amodei.
\newblock The adolescence of technology: {C}onfronting and overcoming the risks
  of powerful {AI}.
\newblock darioamodei.com, January 2026.
\newblock URL
  \url{https://darioamodei.com/essay/the-adolescence-of-technology}.

\bibitem[Baird et~al.(2026)Baird, Carpanelli, Xu, and Xu]{baird2026}
Matthew Baird, Mar Carpanelli, Brian Xu, and Kevin Xu.
\newblock Firms' {GitHub Copilot} adoption and labor market outcomes for
  software engineers.
\newblock \emph{Contemporary Economic Policy}, 44\penalty0 (4):\penalty0
  767--788, 2026.
\newblock \doi{10.1111/coep.70035}.

\bibitem[Brynjolfsson et~al.(2025)Brynjolfsson, Li, and
  Raymond]{brynjolfsson2025}
Erik Brynjolfsson, Danielle Li, and Lindsey Raymond.
\newblock Generative {AI} at work.
\newblock \emph{The Quarterly Journal of Economics}, 140\penalty0 (2):\penalty0
  889--942, 2025.
\newblock \doi{10.1093/qje/qjae044}.

\bibitem[Brynjolfsson et~al.(2026)Brynjolfsson, Chandar, and
  Chen]{brynjolfsson2026}
Erik Brynjolfsson, Bharat Chandar, and Ruyu Chen.
\newblock Canaries in the coal mine? {S}ix facts about the recent employment
  effects of artificial intelligence.
\newblock Working paper, Stanford Digital Economy Lab, August 2026.
\newblock URL
  \url{https://digitaleconomy.stanford.edu/app/uploads/2026/08/Canaries_August2026.pdf}.

\bibitem[Clark(2025{\natexlab{a}})]{clark2025a}
Lindsay Clark.
\newblock No new engineer hires this year as {AI} coding tools boost
  productivity, says {Salesforce}.
\newblock The Register, February 2025{\natexlab{a}}.
\newblock URL
  \url{https://www.theregister.com/2025/02/27/salesforce_misses_revenue_guidance/}.

\bibitem[Clark(2025{\natexlab{b}})]{clark2025b}
Lindsay Clark.
\newblock {Salesforce} sacrifices 4,000 support jobs on the altar of {AI}.
\newblock The Register, September 2025{\natexlab{b}}.
\newblock URL
  \url{https://www.theregister.com/2025/09/02/salesforce_4000_jobs_ai}.

\bibitem[{Dell'Acqua} et~al.(2026){Dell'Acqua}, McFowland, Mollick, Lifshitz,
  Kellogg, Rajendran, Krayer, Candelon, and Lakhani]{dellacqua2026}
Fabrizio {Dell'Acqua}, Edward McFowland, III, Ethan Mollick, Hila Lifshitz,
  Katherine~C. Kellogg, Saran Rajendran, Lisa Krayer, Fran{\c{c}}ois Candelon,
  and Karim~R. Lakhani.
\newblock Navigating the jagged technological frontier: {F}ield experimental
  evidence of the effects of artificial intelligence on knowledge worker
  productivity and quality.
\newblock \emph{Organization Science}, 37\penalty0 (2):\penalty0 403--423,
  2026.
\newblock \doi{10.1287/orsc.2025.21838}.

\bibitem[Eloundou et~al.(2024)Eloundou, Manning, Mishkin, and
  Rock]{eloundou2024}
Tyna Eloundou, Sam Manning, Pamela Mishkin, and Daniel Rock.
\newblock {GPTs} are {GPTs}: Labor market impact potential of {LLMs}.
\newblock \emph{Science}, 384\penalty0 (6702):\penalty0 1306--1308, 2024.
\newblock \doi{10.1126/science.adj0998}.

\bibitem[{Federal Reserve Bank of New York}(2026)]{nyfed2026}
{Federal Reserve Bank of New York}.
\newblock The labor market for recent college graduates, November 2026.
\newblock URL \url{https://www.newyorkfed.org/research/college-labor-market}.
\newblock Accessed 15 November 2026.

\bibitem[Felten et~al.(2023)Felten, Raj, and Seamans]{felten2023}
Edward~W. Felten, Manav Raj, and Robert Seamans.
\newblock Occupational heterogeneity in exposure to generative {AI}.
\newblock SSRN, 2023.
\newblock URL \url{https://doi.org/10.2139/ssrn.4414065}.
\newblock Preprint.

\bibitem[Fore(2026)]{fore2026}
Preston Fore.
\newblock {IBM} is tripling the number of {Gen Z} entry-level jobs after
  finding the limits of {AI} adoption.
\newblock Fortune, February 2026.
\newblock URL
  \url{https://fortune.com/2026/02/13/tech-giant-ibm-tripling-gen-z-entry-level-hiring-according-to-chro-rewriting-jobs-ai-era/}.

\bibitem[Forristal(2025)]{forristal2025}
Lauren Forristal.
\newblock Shopify {CEO} tells teams to consider using {AI} before growing
  headcount.
\newblock TechCrunch, April 2025.
\newblock URL
  \url{https://techcrunch.com/2025/04/07/shopify-ceo-tells-teams-to-consider-using-ai-before-growing-headcount}.

\bibitem[{Indeed Hiring Lab}(2026)]{indeed2026postings}
{Indeed Hiring Lab}.
\newblock Job postings tracker and {AI} tracker.
\newblock GitHub, 2026.
\newblock URL \url{https://github.com/hiring-lab/job_postings_tracker}.
\newblock Accessed 15 November 2026.

\bibitem[Jassy(2025)]{jassy2025}
Andy Jassy.
\newblock Message from {CEO} {Andy Jassy}: {S}ome thoughts on generative {AI}.
\newblock Amazon, June 2025.
\newblock URL
  \url{https://www.aboutamazon.com/news/company-news/amazon-ceo-andy-jassy-on-generative-ai}.

\bibitem[Li et~al.(2025)Li, Chong, Wong, and Wu]{li2025}
Kam~Cheong Li, Grace Ho~Lan Chong, Billy Tak~Ming Wong, and Manfred Man~Fat Wu.
\newblock A {TAM}-based analysis of {Hong Kong} undergraduate students'
  attitudes toward generative {AI} in higher education and employment.
\newblock \emph{Education Sciences}, 15\penalty0 (7), 2025.
\newblock \doi{10.3390/educsci15070798}.

\bibitem[Liu et~al.(2026{\natexlab{a}})Liu, Xu, Nan, Li, and Tan]{liu2026}
Jin Liu, Xingchen Xu, Xi~Nan, Yongjun Li, and Yong Tan.
\newblock ``{Generate}'' the future of work through {AI}: {E}mpirical evidence
  from online labor markets.
\newblock \emph{Information Systems Research}, 2026{\natexlab{a}}.
\newblock \doi{10.1287/isre.2023.0461}.
\newblock Advance online publication.

\bibitem[Liu et~al.(2026{\natexlab{b}})Liu, Xu, Nan, Li, and
  Tan]{liu2026preprint}
Jin Liu, Xingchen Xu, Xi~Nan, Yongjun Li, and Yong Tan.
\newblock ``{Generate}'' the future of work through {AI}: {E}mpirical evidence
  from online labor markets.
\newblock arXiv, 2026{\natexlab{b}}.
\newblock URL \url{https://doi.org/10.48550/arXiv.2308.05201}.
\newblock Preprint, version 4.

\bibitem[Liu et~al.(2025)Liu, Zhang, and Wei]{liu2025}
Xin Liu, Longxin Zhang, and Xiaochong Wei.
\newblock Generative artificial intelligence literacy: {S}cale development and
  its effect on job performance.
\newblock \emph{Behavioral Sciences}, 15\penalty0 (6), 2025.
\newblock \doi{10.3390/bs15060811}.

\bibitem[Massenkoff and McCrory(2026)]{massenkoff2026}
Maxim Massenkoff and Peter McCrory.
\newblock Labor market impacts of {AI}: {A} new measure and early evidence.
\newblock Anthropic, March 2026.
\newblock URL \url{https://www.anthropic.com/research/labor-market-impacts}.

\bibitem[{National Center for O*NET Development}(n.d.)]{onet2019crosswalk}
{National Center for O*NET Development}.
\newblock {O*NET-SOC} 2019 to 2018 {SOC} crosswalk.
\newblock O*NET Resource Center, n.d.
\newblock URL \url{https://www.onetcenter.org/taxonomy/2019/soc.html}.
\newblock Accessed 15 November 2026.

\bibitem[Noy and Zhang(2023{\natexlab{a}})]{noy2023}
Shakked Noy and Whitney Zhang.
\newblock Experimental evidence on the productivity effects of generative
  artificial intelligence.
\newblock \emph{Science}, 381\penalty0 (6654):\penalty0 187--192,
  2023{\natexlab{a}}.
\newblock \doi{10.1126/science.adh2586}.

\bibitem[Noy and Zhang(2023{\natexlab{b}})]{noy2023manuscript}
Shakked Noy and Whitney Zhang.
\newblock Experimental evidence on the productivity effects of generative
  artificial intelligence, 2023{\natexlab{b}}.
\newblock URL \url{https://shakkednoy.com/Noy%20Zhang%20NBER%20SI.pdf}.

\bibitem[{OpenAI}(2024)]{openai2024gpts}
{OpenAI}.
\newblock {GPTs-are-GPTs}: Occupation-level exposure data (occ\_level.csv).
\newblock GitHub repository, 2024.
\newblock URL \url{https://github.com/openai/GPTs-are-GPTs}.
\newblock MIT License.

\bibitem[{Revelio Labs}(2026)]{revelio2026}
{Revelio Labs}.
\newblock Revelio public labor statistics, {October} 2026 release, 2026.
\newblock URL \url{https://www.reveliolabs.com/public-labor-statistics}.
\newblock Accessed 15 November 2026.

\bibitem[Sharwood(2025)]{sharwood2025}
Simon Sharwood.
\newblock {AWS} {CEO} says using {AI} to replace junior staff is `dumbest thing
  {I've} ever heard'.
\newblock The Register, August 2025.
\newblock URL
  \url{https://www.theregister.com/2025/08/21/aws_ceo_entry_level_jobs_opinion/}.

\bibitem[Tan(2026)]{tan2026}
Lauren Tan.
\newblock All code is slop (except mine).
\newblock AI Engineer CODE 2026, November 2026.
\newblock URL \url{https://ai.engineer/code/2026/talks/lauren-tan}.
\newblock Quotations from the third-party transcript of the recording at
  \url{https://www.usetranscribe.io/yt/O_zcc6Xl12g/code-quality-spacex}.

\bibitem[Tomlinson et~al.(2026)Tomlinson, Jaffe, Wang, Counts, and
  Suri]{tomlinson2026}
Kiran Tomlinson, Sonia Jaffe, Will Wang, Scott Counts, and Siddharth Suri.
\newblock Working with {AI}: {M}easuring the applicability of generative {AI}
  to occupations.
\newblock arXiv, 2026.
\newblock URL \url{https://doi.org/10.48550/arXiv.2507.07935}.
\newblock Preprint, version 7.

\bibitem[{U.S. Bureau of Labor Statistics}(2026)]{bls2026}
{U.S. Bureau of Labor Statistics}.
\newblock Labor force statistics from the {Current Population Survey}:
  {U}nemployment rate and employment level, 20--24 years (series {LNS14000036}
  and {LNS12000036}), 2026.
\newblock URL \url{https://data.bls.gov/timeseries/LNS14000036}.
\newblock Accessed 15 November 2026.

\bibitem[{U.S. Census Bureau}(2026)]{census2026cps}
{U.S. Census Bureau}.
\newblock {Current Population Survey} basic monthly public-use files, {January}
  2015 to {October} 2026, 2026.
\newblock URL \url{https://www2.census.gov/programs-surveys/cps/datasets/}.
\newblock Accessed 15 November 2026.

\bibitem[{U.S. Census Bureau}(n.d.)]{census2018crosswalk}
{U.S. Census Bureau}.
\newblock 2018 occupation code list and crosswalk, n.d.
\newblock URL
  \url{https://www2.census.gov/programs-surveys/demo/guidance/industry-occupation/2018-occupation-code-list-and-crosswalk.xlsx}.
\newblock Accessed 15 November 2026.

\bibitem[Wu and Liu(2026)]{wu2026}
Brandon Wu and Larry Liu.
\newblock Young employment diverged across five professional services during
  the spread of generative {AI}.
\newblock \emph{Societies}, 16\penalty0 (11), 2026.
\newblock \doi{10.3390/soc16110376}.

\end{thebibliography}

\appendix
\setlength{\intextsep}{8pt plus 2pt minus 2pt}

\section{Literature Search Protocol}
\label{app:search}

\paragraph{Databases and limiters} OpenAlex (works API), Crossref (REST API, relevance ranked) and Semantic Scholar (Graph API), searched on 15 November 2026. Limiters: publication years 2016--2026; articles or preprints (journal articles in Semantic Scholar); a DOI. Semantic Scholar refused queries Q3, Q4 and Q7 on every attempt (HTTP 429); those queries have OpenAlex and Crossref results only.

\paragraph{Eligibility} A research article with a DOI, published 2016--2026, with a stated method, reporting its sample, setting, method and findings, and relevant to the employment shift or to responses to it. Peer-reviewed articles came first; working papers from recognized research institutions only as the primary evidence on the outcome.

\paragraph{Screening} The top 25 results of each query and database were screened by title, then abstract (top 10 for the known-item search). Ten articles were selected: nine are reviewed in Section~\ref{sec:related}; one could not be read and is discussed only in Section~\ref{sec:limitations}. Three eligible articles were held back as alternates, and twelve preprints and working papers were excluded under the peer-review-first rule. A log of every query, response and decision is in the replication files.

\paragraph{Queries} Employment and exposure: (Q1) ``generative AI'' employment ``young workers''; (Q2) ``large language models'' labor market exposure occupations; (Q3) ``early-career'' employment ``artificial intelligence''; (Q4) ``entry-level'' hiring ``generative AI''. Productivity and skills: (Q5) ``generative AI'' productivity novice workers field experiment; (Q6) ``AI literacy'' ``job performance''; (Q7) ``generative AI'' students employment expectations. Known item: (Q8) the title of the payroll study, searched in OpenAlex and Crossref for any DOI or published version; none was found.

\section{Occupation Coding and Exposure Crosswalk}
\label{app:crosswalk}

\paragraph{Census codes to SOC 2018} A CPS public-use code covers its own 2018 Census code and every Census code listed as combined into it. Each detailed SOC 2018 code goes to the CPS code whose pattern matches it most specifically: exact six digits, then wildcards by number of fixed digits, then broad and minor groups. No ties occurred. For example, ``Chief executives'' receives SOC 11-1011 only, because 11-1021 belongs to general and operations managers. The plan's wording averaged every matched SOC code; that literal reading changes 58 codes and gives a larger estimate (Section~\ref{sec:robust}).

\paragraph{Fallbacks} A CPS code with no matching SOC code in a measure's table takes the mean of its SOC broad group, then of its SOC minor group (a third tier added before estimation so that a few residual codes are scored).

\paragraph{2010 to 2018 codes} Codes listed on the Census ``Occ Code Changes'' sheet map as listed; all others map by same-row pairs of the ``2010 to 2018 Crosswalk'' sheet. Split codes are allocated by 2020--2021 employment shares, which are the same at every age, so the placebo carries some allocation error, small in weight (Section~\ref{sec:data}).

\paragraph{Language-modeling index} The Bureau of Labor Statistics SOC 2010-to-2018 crosswalk could not be downloaded, so this measure uses a link built from the Census crosswalk; codes split in 2018 share a value.

\section{Additional Results}
\label{app:additional}

\begin{table}[H]
\centering
\caption{Event-Study Coefficients After the Reference Quarter}
\label{tab:event}
\scriptsize
\setlength{\tabcolsep}{3pt}
\begin{tabular}{@{}l S[table-format=-1.3] l S[table-format=-1.3] l l S[table-format=-1.3] l S[table-format=-1.3] l@{}}
\toprule
& \multicolumn{2}{c}{vs.\ Sep--Nov 2022} & \multicolumn{2}{c}{vs.\ base year\textsuperscript{a}} & & \multicolumn{2}{c}{vs.\ Sep--Nov 2022} & \multicolumn{2}{c}{vs.\ base year\textsuperscript{a}} \\
\cmidrule(lr){2-3}\cmidrule(lr){4-5}\cmidrule(lr){7-8}\cmidrule(l){9-10}
Quarter & {DDD} & {95\% CI} & {DDD} & {95\% CI} & Quarter & {DDD} & {95\% CI} & {DDD} & {95\% CI} \\
\midrule
Feb 2023 & -0.074 & $-0.170$ to $0.014$ & -0.042 & $-0.128$ to $0.046$ & Feb 2025 & -0.046 & $-0.158$ to $0.066$ & -0.014 & $-0.106$ to $0.077$ \\
May 2023 & -0.072 & $-0.183$ to $0.039$ & -0.040 & $-0.125$ to $0.042$ & May 2025 & -0.116 & $-0.228$ to $0.001$ & -0.083 & $-0.177$ to $0.012$ \\
Aug 2023 & -0.037 & $-0.139$ to $0.074$ & -0.005 & $-0.090$ to $0.081$ & Aug 2025 & -0.090 & $-0.209$ to $0.011$ & -0.058 & $-0.149$ to $0.029$ \\
Nov 2023\textsuperscript{b} & -0.106 & $-0.208$ to $-0.0003$ & -0.074 & $-0.159$ to $0.018$ & Nov 2025\textsuperscript{b,c} & -0.132 & $-0.244$ to $-0.028$ & -0.100 & $-0.188$ to $-0.004$ \\
Feb 2024 & -0.089 & $-0.197$ to $0.018$ & -0.056 & $-0.147$ to $0.035$ & Feb 2026 & -0.083 & $-0.194$ to $0.030$ & -0.050 & $-0.147$ to $0.046$ \\
May 2024 & -0.066 & $-0.187$ to $0.041$ & -0.034 & $-0.123$ to $0.057$ & May 2026\textsuperscript{b} & -0.159 & $-0.280$ to $-0.045$ & -0.127 & $-0.231$ to $-0.035$ \\
Aug 2024 & -0.016 & $-0.134$ to $0.100$ & 0.016 & $-0.074$ to $0.103$ & Aug 2026\textsuperscript{b} & -0.212 & $-0.332$ to $-0.103$ & -0.179 & $-0.278$ to $-0.083$ \\
Nov 2024 & -0.086 & $-0.189$ to $0.027$ & -0.054 & $-0.138$ to $0.038$ & Nov 2026\textsuperscript{b,c} & -0.206 & $-0.333$ to $-0.080$ & -0.173 & $-0.280$ to $-0.067$ \\
\bottomrule
\end{tabular}
\floatnote{Author's calculations from the CPS basic monthly public-use files \citep{census2026cps}. DDD in log points (ages 22--25 vs.\ 35--49, Q4--Q5 vs.\ Q1--Q3, main measure; a ratio of ratios); household-clustered bootstrap 95\% intervals; quarters labeled by their last month; an interval end that would round to zero is shown to four decimals. The two DDD columns differ by 0.032 before rounding. \textsuperscript{a}Not pre-specified. \textsuperscript{b}Within-month and household-clustered intervals both exclude zero, against the reference quarter. \textsuperscript{c}Two months: no October 2025 file; September and October 2026 only.}
\end{table}

\begin{table}[H]
\centering
\caption{Robustness of the Primary Estimate: Exposure Measures, Inference and Placebos}
\label{tab:robust}
\scriptsize
\setlength{\tabcolsep}{3pt}
\begin{tabular}{@{}l S[table-format=-1.3] l l l S[table-format=-1.3] l@{}}
\toprule
& \multicolumn{4}{c}{DDD, Dec 2024--Oct 2026} & \multicolumn{2}{c}{Placebo, 2018--19 vs.\ 2015} \\
\cmidrule(lr){2-5}\cmidrule(l){6-7}
Measure & {Estimate} & {Household} & {State\textsuperscript{a}} & {Occupation\textsuperscript{a}} & {Estimate} & {Household} \\
\midrule
GPT-4 $\beta$ (main) & -0.095 & $-0.155$ to $-0.032$ & $-0.153$ to $-0.043$ & $-0.166$ to $-0.023$ & 0.016 & $-0.036$ to $0.069$ \\
Human-rated $\beta$ & -0.073 & $-0.134$ to $-0.014$ & $-0.136$ to $-0.013$ & $-0.146$ to $-0.001$ & 0.024 & $-0.028$ to $0.073$ \\
AI applicability & -0.066 & $-0.120$ to $-0.011$ & $-0.121$ to $-0.005$ & $-0.138$ to $0.006$ & -0.026 & $-0.071$ to $0.023$ \\
Language-modeling index & -0.065 & $-0.126$ to $-0.005$ & $-0.128$ to $-0.006$ & $-0.147$ to $0.017$ & 0.059 & $0.009$ to $0.111$ \\
Observed usage & -0.074 & $-0.135$ to $-0.012$ & $-0.122$ to $-0.025$ & $-0.152$ to $0.005$ & 0.029 & $-0.021$ to $0.082$ \\
\addlinespace
Literal occupation mapping\textsuperscript{a} & -0.117 & $-0.176$ to $-0.056$ & $-0.175$ to $-0.063$ & $-0.189$ to $-0.044$ & & \\
\bottomrule
\end{tabular}
\floatnote{Author's calculations from the CPS basic monthly public-use files \citep{census2026cps}. DDD in log points (ages 22--25 vs.\ 35--49, a ratio of ratios). 95\% intervals: household-clustered bootstrap (``Household''); bootstrap over 51 state units (``State''); jackknife over 525 occupation codes (``Occupation''; estimate $\pm$ 1.96 jackknife standard errors). \textsuperscript{a}Not pre-specified.}
\end{table}

\section{Executive and Practitioner Statements}
\label{app:statements}

\begin{table}[H]
\centering
\caption{Public Statements on AI, Output and Hiring, 2025--2026}
\label{tab:statements}
\scriptsize
\begin{tabularx}{\linewidth}{@{}L{3.3cm} Y L{3.3cm}@{}}
\toprule
Speaker, date and source & Exact words & What it does not show \\
\midrule
Lauren Tan, principal engineer, 11 Nov 2026 \citep{tan2026} & ``I shipped 3,000 pull requests to production'' (last month); ``our team shipped a ridiculous 11,000 pull requests to production'' & Per month, not per day; self-reported; not headcount, quality or junior hiring \\ \addlinespace
Tobi L\"utke, Shopify, 7 Apr 2025 \citep{forristal2025} & ``Before asking for more headcount and resources, teams must demonstrate why they cannot get what they want done using AI'' & A hiring rule, not a measured change \\ \addlinespace
Andy Jassy, Amazon, 17 Jun 2025 \citep{jassy2025} & ``We will need fewer people doing some of the jobs that are being done today, and more people doing other types of jobs.'' & An expectation; no numbers or timing \\ \addlinespace
Marc Benioff, Salesforce, 27 Feb 2025 \citep{clark2025a} & ``And we're not going to hire any new engineers this year.'' & One firm's plan \\ \addlinespace
Marc Benioff, Salesforce, 2 Sep 2025 \citep{clark2025b} & ``I've reduced it from 9,000 heads to about 5,000 because I need less heads'' & Support staff at one firm; not entry-level hiring \\ \addlinespace
Matt Garman, AWS, 21 Aug 2025 \citep{sharwood2025} & ``My view is you absolutely want to keep hiring kids out of college and teaching them the right ways to go build software.'' & A view, not a hiring count \\ \addlinespace
Nickle LaMoreaux, IBM, 13 Feb 2026 \citep{fore2026} & ``We are tripling our entry-level hiring, and yes, that is for software developers and all these jobs we're being told AI can do.'' & No base number or timeframe \\ \addlinespace
Dario Amodei, Anthropic, 26 Jan 2026 \citep{amodei2026} & ``I can simultaneously think that AI will disrupt 50\% of entry-level white-collar jobs over 1--5 years'' & A forecast by the head of an AI company \\
\bottomrule
\end{tabularx}
\floatnote{Quotations are exact, from the source cited in each row, and not audited; dates are the source's publication dates. Tan: from a third-party machine-generated transcript of the talk recording (the event page's own transcript renders the words differently).}
\end{table}

\end{document}